\documentclass[%
 reprint,
superscriptaddress,
 amsmath,amssymb,
 aps,
prl,
]{revtex4-2}

\usepackage{graphicx}
\usepackage{dcolumn}
\usepackage{amsmath,amssymb,amsfonts}%
\usepackage{amsthm}%
\usepackage{mathrsfs}%
\usepackage{newtx}
\usepackage{physics2}
\usephysicsmodule{ab, ab.braket}
\usepackage{bm}
\usepackage[normalem]{ulem}
\usepackage{xcolor}
\usepackage{comment}

\newcommand{\so}{\Delta_{\mathrm{so}}}

\newcommand{\kF}{k_{\mathrm{F}}}

\newcommand{\Tc}{T_{\mathrm{c}}}
\newcommand{\sgn}[1]{\mathrm{sgn}(#1)}

\newcommand{\qst}{q}
\newcommand{\ratio}{|\hat{\Delta}_{\twoQq}/\hat{\Delta}_{\qst}|}
\newcommand{\Qheli}{Q}
\newcommand{\phik}{\phi_{\bm{k}}}
\newcommand{\omegac}{\omega_{\mathrm{c}}}

\newcommand{\twoQq}{2\Qheli-\qst}
\newcommand{\beff}{b_{\mathrm{eff}}}
\DeclareRobustCommand{\erase}{\bgroup\markoverwith{\textcolor{red}{\rule[.5ex]{2pt}{0.4pt}}}\ULon}
\usepackage[colorlinks,allcolors=blue]{hyperref}

\begin{document}

\title{Gray Soliton Lattice Emerging from the Helical State of Rashba Superconductors}

\author{Kohei Mukasa}
\email{mukasa.kohei.p7@dc.tohoku.ac.jp}
\affiliation{%
Department of Applied Physics, School of Engineering, Tohoku University, Sendai 980-8579, Japan
}%
\author{Yusuke Masaki}
\email{yusuke.masaki.c1@tohoku.ac.jp}
\affiliation{%
Department of Applied Physics, School of Engineering, Tohoku University, Sendai 980-8579, Japan
}%
\affiliation{
Research and Education Center for Natural Sciences, Keio University, Hiyoshi 4-1-1, Yokohama, Kanagawa 223-8521, Japan
}

\date{\today}

\begin{abstract}
Rashba superconductors under a magnetic field host finite-momentum superconductivity, which has attracted renewed attention as an intrinsic mechanism of the superconducting diode effect.
Accordingly, finite-momentum pairing in these systems has been studied extensively, yet the fundamental properties of the amplitude-modulated stripe state, which competes with the phase-modulated helical state, remain unclear.
Using fully self-consistent quasiclassical calculations, we determine the equilibrium finite-momentum states and their phase diagram.
At low temperatures, the stripe state near its low-field boundary forms a lattice of gray solitons embedded in the helical state, and the transition at this boundary is driven first order by an attractive interaction between the solitons.
We also show that Andreev bound states at the gray soliton cores provide a local spectroscopic signature of finite-momentum pairing, which is absent in the helical state with a uniform amplitude.
Our findings reveal the key role of solitons in both the thermodynamics and excitation spectra of finite-momentum superconductivity in Rashba systems.
\end{abstract}

\maketitle
\textit{Introduction}---\label{introduction}
The Fulde--Ferrell (FF) and Larkin--Ovchinnikov (LO) states are classic examples of superconductivity in which Cooper pairs acquire a finite center-of-mass momentum under a strong Zeeman field~\cite{fulde_superconductivity_1964,larkin_nonuniform_1965,matsuda_fuldeferrelllarkinovchinnikov_2007}. 
In the FF state, the phase of the order parameter winds in space while its amplitude remains uniform. 
In the LO state, the amplitude is spatially modulated, and the phase periodically jumps by $\pi$ across nodes. 
In particular, near the boundary with the uniform Bardeen--Cooper--Schrieffer state, the LO state can be regarded as a lattice of black solitons, at whose cores the order parameter vanishes and Andreev bound states form.
This modulation gives rise to characteristic spatial structures in the local quasiparticle spectrum and the magnetization profile~\cite{buzdin_generalized_1997, machida_superconductivity_1984, burkhardt_fulde-ferrell-larkin-ovchinnikov_1994, matsuo_phase_1998, suzuki_field_2011, wang_local_2006, vorontsov_phase_2005, mizushima_fuldeferrelllarkinovchinnikov_2014, mizushima_topological_2005}.
More than six decades after the original proposals, experiments continue to uncover signatures of such finite-momentum pairing~\cite{radovan_magnetic_2003, mayaffre_evidence_2014, sugiura_josephson_2019, imajo_emergent_2022, kinjo_superconducting_2022}, yet determining how the condensate is modulated in space remains a challenge.
\par
In noncentrosymmetric superconductors, the interplay between the antisymmetric spin-orbit coupling and a magnetic field, which breaks time-reversal symmetry, also favors finite-momentum pairing.
The simplest form is the helical state, in which only the phase of the order parameter is modulated as in the FF state~\cite{agterberg_magnetic-field-induced_2007, kaur_helical_2005, dimitrova_theory_2007, smidman_superconductivity_2017, houzet_quasiclassical_2015, yuan_topological_2021, zwicknagl_critical_2017}.
Helical superconductivity has recently acquired renewed significance as a possible origin of the intrinsic superconducting diode effect (SDE)~\cite{daido_intrinsic_2022, daido_superconducting_2022, ilic_theory_2022, yuan_supercurrent_2022, he_phenomenological_2022, daido_nonreciprocal_2025}, the nonreciprocity of the critical current~\cite{ando_observation_2020, nagaosa_nonreciprocal_2024}.
Calculations assuming the helical state predict that the diode efficiency reverses its sign around the field at which the pair momentum of the helical state jumps or changes rapidly~\cite{daido_intrinsic_2022, daido_superconducting_2022, ilic_theory_2022}.
However, an amplitude-modulated state, known as the stripe state, is predicted to compete with the helical state in this field range~\cite{barzykin_inhomogeneous_2002, agterberg_magnetic-field-induced_2007, dimitrova_theory_2007, agterberg_microscopic_2014, aoyama_stripe_2024, xie_inhomogeneous_2024}, so that the SDE there, including the field-induced sign reversals observed experimentally~\cite{kawarazaki_magnetic-field-induced_2022}, cannot be inferred from the helical state alone.
Although previous studies, based mainly on Ginzburg--Landau (GL) theory, have identified an instability of the helical state toward the stripe state~\cite{agterberg_magnetic-field-induced_2007, agterberg_microscopic_2014, aoyama_stripe_2024}, the equilibrium helical--stripe boundary and the nature of the transition across it remain unclear, especially at low temperatures.
Moreover, whereas the LO state emerges from a uniform condensate, the stripe state develops on a helical background with a finite phase gradient, so that its real-space structure and the experimental signatures that could reveal it remain open questions.
Clarifying the nature of the stripe state is therefore essential not only for understanding the SDE but also for a fundamental understanding of finite-momentum superconductivity in noncentrosymmetric systems.
\par
\begin{figure*}[tb]
    \centering
    \includegraphics[width=\linewidth]{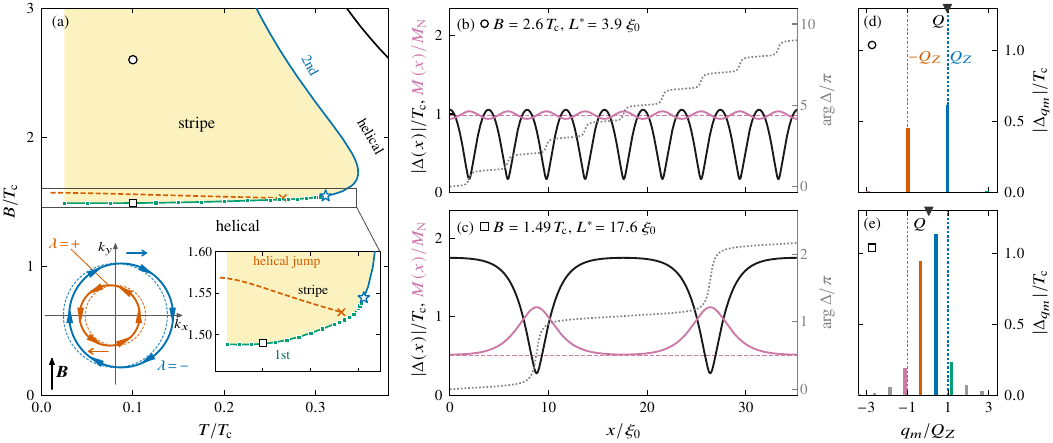}
    \caption{%
    (a) $B$-$T$ phase diagram for $\delta N=0.05$.
    The black line denotes the second-order transition between the normal phase and the superconducting phase, and the orange dashed line is the first-order transition between the weak and strong helical states, ending at a critical point (cross).
    The blue line shows the second-order transition between the helical phase and the stripe phase (shaded) obtained from $a=0$.
    The green line with squares represents the first-order transition to the stripe phase determined by the self-consistent calculation, and meets the blue line at the tricritical point (star).
    The open circle and open square indicate the parameters for panels (b,d) and (c,e), respectively.
    Insets: (left) a schematic of the Fermi surfaces of the two bands $\lambda=\pm$ shifted by $\mp Q_Z/2$ (dashed: $B=0$) and (right) an enlarged view of the low-field region.
    (b),(c) Spatial profiles obtained from the self-consistent calculation at $T=0.1\,\Tc$ for (b) $B=2.6\,\Tc$ and (c) $B=1.49\,\Tc$: amplitude $|\Delta(x)|$ (black), phase $\arg\Delta(x)$ (gray dotted, right axis), and magnetization $M(x)/M_{\mathrm{N}}$ (pink; the thin dashed line is that of the helical state).
    (d),(e) Fourier components $|\Delta_{q_m}|$ of the order parameter in (b) and (c) at $q_m=(W^*+2\pi m)/L^*$, where $W^*=\arg[\Delta(x+L^*)/\Delta(x)]$ is the phase change per period.}
    \label{fig:phase_diagram}
\end{figure*}

In this letter, we address these issues by determining the global phase diagram [Fig.~\ref{fig:phase_diagram}(a)] of the Rashba--Zeeman model, a minimal model of a two-dimensional (2D) Rashba superconductor under an in-plane Zeeman field~\cite{houzet_quasiclassical_2015, ilic_theory_2022}, using fully self-consistent quasiclassical calculations.
On the high-field side, we recover the previously predicted continuous transition~\cite{agterberg_microscopic_2014, aoyama_stripe_2024}.
Toward lower fields, this transition line terminates at a tricritical point, from which a first-order boundary of the stripe phase extends.
This first-order transition preempts the jump in the pair momentum of the helical state, suggesting that the stripe state is relevant to the SDE.
At low temperatures, the stripe state near the first-order boundary forms a lattice of gray solitons, i.e., solitons with a nonzero core amplitude~\cite{carr_stationary_2000a,efimkin_moving_2015}, embedded in the helical state.
In this regime, the first-order transition is driven by an attractive interaction between the solitons, so that the soliton density jumps from zero to a finite value.
In the conventional LO transition, the interaction between solitons is instead repulsive, so that their density grows continuously from zero~\cite{burkhardt_fulde-ferrell-larkin-ovchinnikov_1994,matsuo_phase_1998}.
We also reveal Andreev bound states at the gray soliton cores, which are absent in the helical state and provide a local spectroscopic signature of finite-momentum pairing.
\par
\textit{Model and quasiclassical theory}---\label{method}
We consider 2D Rashba superconductor with spin-singlet $s$-wave pairing under an in-plane Zeeman field.
The normal-state Hamiltonian is
\begin{equation}
\label{eq:H0}
    H_0(\bm{k}) = \xi_{\bm{k}} + \ab(\so\,\bm{e}_z\times\bar{\bm{k}} + \bm{B})\cdot\bm{\sigma},
\end{equation}
where $\xi_{\bm{k}} = k^2/2m-\mu$, $\bar{\bm{k}}=\bm{k}/\kF$ with $\kF=\sqrt{2m\mu}$, $\so>0$ is the strength of the Rashba spin-orbit coupling (RSOC), and $\bm{B}=B\bm{e}_y$ is the Zeeman field in energy units ($\hbar=k_{\mathrm{B}}=1$).
We neglect the orbital effect of the in-plane field.
We focus on the strong spin-orbit regime $\Tc,\,B\ll\so\ll\mu$, where interband pairing is negligible and Cooper pairs are formed within each helical band $\lambda=\pm$.
To leading order in $\so/\mu$, the two bands share the isotropic Fermi velocity $\bm{\varv}_{\mathrm{F}} = \varv_{\mathrm{F}}\hat{\bm{k}}$, where $\hat{\bm{k}}=(\cos\phik,\sin\phik)$ with the azimuthal angle $\phik$ in the 2D momentum space, while their densities of states differ as $N_\lambda = N_0(1-\lambda\delta N)$ with $\delta N = \so/2\mu$ and the average $N_0$ per band~\cite{ilic_theory_2022,aoyama_stripe_2024}.
The field $\bm{B}\parallel\bm{e}_y$ shifts the Fermi surface of band $\lambda$ by $-\lambda B/\varv_{\mathrm{F}}$ along $k_x$~\cite{smidman_superconductivity_2017} as shown in the inset in Fig.~\ref{fig:phase_diagram}~(a), so that each band favors the pair momentum $-\lambda Q_Z$ with $Q_Z\equiv 2B/\varv_{\mathrm{F}}$.
We thus assume the spatial variation of the order parameter to the $x$ direction.
\par
Based on the above assumptions, the quasiclassical Green's functions $g_\lambda$, $f_\lambda$, and $\bar{f}_\lambda$, all functions of $(\omega_n,\hat{\bm{k}},x)$, obey the Eilenberger equations~\cite{dan_quasiclassical_2015,ilic_theory_2022,houzet_quasiclassical_2015,agterberg_magnetic-field-induced_2007,agterberg_microscopic_2014,dimitrova_theory_2007}
\begin{align}
\label{eq:Eilenberger_f}
    \ab[\omega_n + i\lambda B\cos\phik + \frac{1}{2}\varv_{\mathrm{F}}\cos\phik\,\partial_x]f_\lambda &= \Delta(x)\,g_\lambda,
\end{align}
with $g_\lambda^2 + f_\lambda\bar{f}_\lambda = 1$, $\bar{f}_{\lambda}(\omega_n, \hat{\bm{k}},x)=f^*_{\lambda}(-\omega_n, \hat{\bm{k}},x)$, where $\omega_n=\pi T(2n+1)$ is the fermionic Matsubara frequency~\cite{SM}.
The gap equation for $\Delta(x)$ reads
\begin{equation}
\label{eq:gap_eq}
    \Delta(x) = \frac{\pi T V}{2}\sum_{|\omega_n|<\omega_{\mathrm{c}},\lambda}N_\lambda\ab<f_\lambda(\omega_n,\hat{\bm{k}},x)>_{\mathrm{FS}},
\end{equation}
where $\omegac$ is the energy cutoff and $\ab<X(\hat{\bm{k}})>_{\mathrm{FS}}\equiv\int_0^{2\pi}(d\phik/2\pi)\,X(\hat{\bm{k}})$ denotes the angular average over the Fermi surface.
The coupling constant $N_0V$ satisfies $1/N_0V = \ln(T/\Tc) + \pi T\sum_{|\omega_n|<\omega_{\mathrm{c}}}1/|\omega_n|$.
To compare the stability of different superconducting states, we use the free-energy density relative to the normal state~\cite{SM,agterberg_magnetic-field-induced_2007,agterberg_microscopic_2014}
\begin{equation}
\label{eq:free_energy}
    \Omega = \frac{1}{L}\int_0^L dx\ab[\frac{|\Delta(x)|^2}{V} - \frac{\pi T}{2}\sum_{\lambda}N_\lambda\ab<I_\lambda(\hat{\bm{k}},x)>_{\mathrm{FS}}],
\end{equation}
with the period $L$ of $|\Delta(x)|$ and $I_\lambda(\hat{\bm{k}},x)=\sum_{|\omega_n|<\omega_{\mathrm{c}}}(\Delta^*(x)f_\lambda+\Delta(x)\bar{f}_\lambda)/[1+\mathrm{sgn}(\omega_n)g_\lambda]$.
Hereafter, we measure energies, including $T$ and $B$, in units of $\Tc$, $\Omega$ in units of $N_0\Tc^2$, and lengths in units of $\xi_0\equiv\varv_{\mathrm{F}}/(2\pi\Tc)$, respectively.
In the following, we set $\delta N =0.05$ and $\omegac = 40\,\Tc$ unless mentioned otherwise.\par
\textit{Helical state}---\label{helical}
For the helical state $\Delta(x)=\Delta_{Q}^{(0)}e^{iQx}$, the quasiclassical Green's functions are obtained analytically as $g_\lambda=g_{0,\lambda}^{(0)}$ and $f_\lambda=f_{Q,\lambda}^{(0)}e^{iQx}$ with
\begin{equation}
\label{eq:helical}
    g_{0,\lambda}^{(0)}=\frac{\omega_{Q,\lambda}}{\sqrt{\omega_{Q,\lambda}^2+|\Delta_{Q}^{(0)}|^2}},\quad
    f_{Q,\lambda}^{(0)}=\frac{\Delta_{Q}^{(0)}}{\sqrt{\omega_{Q,\lambda}^2+|\Delta_{Q}^{(0)}|^2}},
\end{equation}
where $\omega_{p,\lambda} \equiv \omega_n + i\ab(\lambda B + \varv_{\mathrm{F}}p/2)\cos\phik$.
We determine $\Delta_Q^{(0)}$ from Eq.~\eqref{eq:gap_eq} and evaluate the corresponding free energy $\Omega_{\mathrm{heli}}(Q)$ using Eq.~\eqref{eq:free_energy}. Its minimization with respect to $Q$ yields the optimal momentum in the helical state.
The helical state exhibits two regimes with small and large $Q$, referred to as the weak and strong helical states, respectively~\cite{ilic_theory_2022,daido_intrinsic_2022}.
At low temperatures, the two states are separated by a first-order transition [orange dashed line in Fig.~\ref{fig:phase_diagram}(a)], at which $Q$ jumps from a small to a large value with increasing $B$. The transition line terminates at a critical point (cross), and at higher temperatures the two regimes are connected by a crossover.
In the weak helical state at low fields, the Fermi-surface shifts are small enough for a common momentum to open gaps on both Fermi surfaces.
The competition between their favored momenta $\pm Q_Z$ results in a small $Q\approx\delta N\,Q_Z$.
At high fields, such a compromise would fail to fully gap either Fermi surface. 
The strong helical state instead adopts $Q\approx Q_Z$ to fully gap the outer Fermi surface ($\lambda = -$) with the larger density of states while leaving the inner Fermi surface gapless.\par
\textit{Instability of the helical state}---\label{GL}
To analyze the instability toward the stripe state, we expand $\Delta(x)$ around the helical state as 
\mbox{$\Delta(x) = \Delta_{\Qheli}^{(0)}e^{i \Qheli x} + \Delta_{\qst}^{(1)}e^{i\qst x} + \Delta_{\twoQq}^{(1)}e^{i(\twoQq)x} + O(\delta^2)$}~\cite{agterberg_magnetic-field-induced_2007,agterberg_microscopic_2014}, where $\delta = (|\Delta_{\qst}^{(1)}|^2
+ |\Delta_{\twoQq}^{(1)}|^2)^{1/2}$
is the amplitude of the stripe component.
The unit vector
$\hat{\bm{\Delta}}
= (\hat{\Delta}_{\qst},\hat{\Delta}_{\twoQq}^{*})^{\mathrm{T}}
= (\Delta_{\qst}^{(1)},\Delta_{\twoQq}^{(1)*})^{\mathrm{T}}/\delta$
is the eigenvector of the linearized gap equation
with eigenvalue $\Lambda(\qst)$.
Solving Eqs.~\eqref{eq:Eilenberger_f} and~\eqref{eq:gap_eq} order by order, we obtain the Landau expansion \mbox{$\Omega = \Omega_{\mathrm{heli}}(Q) + a\,\delta^2 + b\,\delta^4 + O(\delta^6)$} with $a=[1-\Lambda(\qst)]/V$ and $b=-\nu(\qst)/2V$, where $\nu(\qst)$ is obtained from the third-order terms in Eq.~\eqref{eq:gap_eq}.
Since a finite $\delta$ also shifts the optimal momentum in the helical state, $Q\to Q+u$ with $u=O(\delta^2)$, minimizing with respect to $u$ renormalizes the quartic coefficient to \mbox{$\beff = b - (\partial_Q a)^2/(2\,\partial_Q^2\Omega_{\mathrm{heli}})$}.
Microscopic details of the GL coefficients are given in Supplemental Materials (SM)~\cite{SM}.
We evaluate $a$ and $\beff$ numerically for the optimal helical state $(\Delta_{\Qheli}^{(0)},\Qheli)$ by choosing $\qst$ that maximizes $\Lambda(\qst)$.
\par
The $a=0$ line with $\beff>0$ bounds the stripe phase as a second-order transition line [blue line in Fig.~\ref{fig:phase_diagram}(a)].
Along this line at high fields, we find from $\hat{\bm{\Delta}}$ that $\ratio\lesssim0.1$ and $\qst\approx-Q$.
Thus, the unstable mode is essentially a single component with momentum $-Q$, and the stripe state near this line takes $\Delta(x)\approx\Delta_{\Qheli}^{(0)}e^{iQx}+\Delta_{-\Qheli}^{(1)}e^{-iQx}$, which is consistent with Refs.~\cite{agterberg_microscopic_2014, aoyama_stripe_2024}.
Along the $a = 0$ line toward lower fields, $\ratio$ increases and $\beff$ decreases to zero at the tricritical point $(T_{\mathrm{tri}},B_{\mathrm{tri}})\simeq(0.311\,\Tc,1.545\,\Tc)$ [star in Fig.~\ref{fig:phase_diagram}(a)], where the second-order line terminates.
Therefore, the transition at fields below $B_{\mathrm{tri}}$ cannot be determined by the GL expansion up to the quartic order, and higher-order contributions are required, which we incorporate through the self-consistent calculation.\par
\textit{Self-consistent stripe states}---\label{SCF}
For a given period $L$, we minimize $\Omega$ under the constraint $|\Delta(x+L)| = |\Delta(x)|$ by solving Eqs.~\eqref{eq:Eilenberger_f} and \eqref{eq:gap_eq} self-consistently with the Riccati parametrization~\cite{schopohl_transformation_1998}.
Further minimization of $\Omega$ with respect to $L$ yields the optimal period $L^*$~\cite{SM}.\par
Figure~\ref{fig:phase_diagram} shows typical spatial profiles of the stripe state obtained from the self-consistent calculation at $T=0.1\, \Tc$ for (b) high-field $B=2.6\,\Tc$ and (c) low-field $B=1.49\,\Tc$, together with their Fourier components in (d) and (e), respectively.
On the high-field side, the two-component structure persists even inside the phase boundary: the order parameter [Fig.~\ref{fig:phase_diagram}(b)] is almost exhausted by the two plane waves with momenta close to $\pm Q_Z$ [Fig.~\ref{fig:phase_diagram}(d)].
Because of the broken inversion symmetry, however, the weights of the two components are unequal, so that the amplitude remains finite at its dips, which is in contrast to the conventional LO state.
\par
\begin{figure}[tb]
    \centering
    \includegraphics[width=\linewidth]{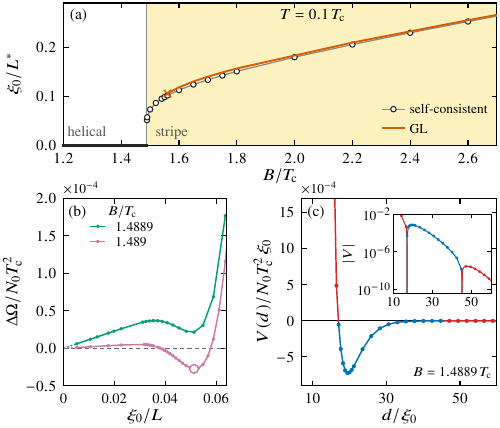}
    \caption{%
    (a) Inverse of the optimal period, $\xi_0/L^*$, of the self-consistent stripe state (circles) at $T=0.1\,\Tc$, compared with $\xi_0|Q-\qst|/2\pi$ of the unstable mode in the GL analysis (orange line).
    The helical state corresponds to $\xi_0/L^*=0$.
    (b) Free energy of the stripe state relative to the helical state, $\Delta\Omega(L)=\Omega(L)-\Omega_{\mathrm{heli}}$, as a function of $\xi_0/L$ at $T=0.1$ for $B=1.4889\,\Tc$ and $1.489\,\Tc$.
    The dotted lines are the linear extrapolations to $L\to\infty$, whose slopes give the energy of an isolated soliton $\varepsilon_1$ in units of $N_0\Tc^2\xi_0$.
    The open circle marks the optimal period.
    (c) Interaction energy $V(d)$ between two solitons separated by a distance $d$ for $B=1.4889\,\Tc$, obtained from the self-consistent calculation with two solitons~\cite{SM}.
    Blue (red) symbols denote attraction, $V<0$ (repulsion, $V>0$).
    Inset: $|V(d)|$ on a logarithmic scale.
    }
    \label{fig:first_order}
\end{figure}

We next turn to the low-field regime, where the stripe state has remained largely unexplored.
At $B=1.49\,\Tc$, below the field of the first-order transition between the helical states, the stripe state has a long period $L^*\simeq17.6\,\xi_0$ with one soliton per period [Fig.~\ref{fig:phase_diagram}(c)].
At the soliton cores, $|\Delta(x)|$ is suppressed but remains finite, and the phase jumps by approximately $0.9\pi$.
These are characteristic features of gray solitons~\cite{carr_stationary_2000a, efimkin_moving_2015}, in contrast to the black solitons in the LO state, which have a node and a phase jump of $\pi$.
Between the solitons, $\Delta(x)$ recovers the weak helical state, $\Delta(x)\approx\Delta_{\Qheli}^{(0)}e^{i\Qheli x}$.
Thus, in this field regime, the stripe state is a lattice of gray solitons embedded in the weak helical state.
Reflecting the nonlinear structure of the solitons, the Fourier spectrum contains several higher harmonics [Fig.~\ref{fig:phase_diagram}(e)], in contrast to the nearly two-component state on the high-field side [Fig.~\ref{fig:phase_diagram}(d)].
In addition, the magnetization $M(x)$ is enhanced at the soliton cores and remains close to the weak-helical value between them [Fig.~\ref{fig:phase_diagram}(c)], whereas it is nearly uniform on the high-field side [Fig.~\ref{fig:phase_diagram}(b)].
The soliton lattice can thus be detected by local probes of the spin magnetization such as NMR.
With increasing $B$, the period shrinks and the higher harmonics are suppressed, so that the soliton lattice evolves continuously into the high-field state [Fig.~\ref{fig:first_order}(a)].

\par
\textit{First-order soliton transition}---\label{first_order}
At fields below $B_{\mathrm{tri}}$, the stripe state emerges from the weak helical state through a first-order transition.
To demonstrate this, Fig.~\ref{fig:first_order}(b) shows the $L$ dependence of the free-energy density of the stripe state relative to the helical state, $\Delta\Omega(L)$ at $T=0.1\,\Tc$.
For $B=1.4889\,\Tc$, $\Delta\Omega$ increases linearly in $1/L$ for small $1/L$, and the slope, which gives the energy of an isolated soliton $\varepsilon_1$, is positive.
At the same time, $\Delta\Omega$ develops a local minimum at a finite period, with a positive minimum value, so that the helical state ($L\to\infty$) is stable.
At a slightly higher field $B=1.489\,\Tc$, this local minimum becomes the global minimum.
Consequently, the optimal period jumps from $L^*=\infty$ to $L^*\simeq19.5\,\xi_0$, resulting in a discontinuous onset of the soliton density $\xi_0/L^*$ at the low-field boundary of the stripe state [Fig.~\ref{fig:first_order}(a)].
The origin of this first-order transition lies in the interaction between solitons. 
The interaction $V(d)$ between two solitons alternates in sign as a function of their distance $d$ [Fig.~\ref{fig:first_order}(c)], reflecting the oscillatory tails with which $\Delta(x)$ approaches the helical state away from the soliton core~\cite{SM}.
The distance $d\simeq19.6\,\xi_0$ at which $V(d)$ is minimized agrees with the period at the local minimum of $\Delta\Omega(L)$ for $B=1.4889\,\Tc$ [Fig.~\ref{fig:first_order}(b)].
As a result, the soliton lattice with the finite $L^*$ is stabilized even for positive $\varepsilon_1$. 
Similar attraction-driven first-order transitions have been discussed previously~\cite{Schaub1985}, including those involving solitons and skyrmions in chiral magnets~\cite{Leonov2018,masaki_instabilities_2020} and vortices in type-1.5 superconductors~
\cite{Babaev2012a,Babaev2017}.
The resulting first-order transition line [solid squares in Fig.~\ref{fig:phase_diagram}(a)] extends from the tricritical point obtained from the GL expansion toward lower fields and temperatures, preempting the first-order transition between the weak and strong helical states.
\par
This is in stark contrast to the conventional BCS--LO transition~\cite{burkhardt_fulde-ferrell-larkin-ovchinnikov_1994,matsuo_phase_1998}, where repulsive interactions between solitons lead to a {\it nucleation-type} continuous transition in de Gennes's classification~\cite{de_gennes_phase_1975}. 
Despite the continuous nature of such transitions, solitons are stable against local perturbations, which can give rise to metastability and intrinsic hysteresis particularly in clean, small samples, as in the cases of vortices near $H_{c1}$~\cite{Bean1964,Konczykowski1991,James1997} and chiral solitons in monoaxial chiral magnets~\cite{Shinozaki2018,masaki_chiral_2018}.
The gray solitons found here are also expected to exhibit such metastability and may thus persist well outside the equilibrium stripe phase.
Unlike the repulsively interacting solitons in the LO state, however, our solitons may form clusters in the dilute regime, analogous to those formed by attractively interacting vortices~\cite{Babaev2005,Babaev2010,Timoshuk2024} and skyrmions~\cite{Loudon2018}.\par
\textit{Gray solitons and local spectra}---\label{LDOS}
To identify spectroscopic signatures of the stripe state, we calculate the local density of states (LDOS) at the amplitude minimum $x=L^*/2$ using the self-consistent solution, $N(E)=\sum_{\lambda}\braket<\rho_{\lambda}(E,\hat{\bm{k}})>_{\mathrm{FS}}$, where $\rho_{\lambda}(E,\hat{\bm{k}})=N_{\lambda}\mathrm{Re}\,g_{\lambda}(-iE+\eta,\hat{\bm{k}},x=L^*/2)$ is the angle-resolved LDOS with a broadening $\eta=0.01\,\Tc$.
\begin{figure}[tb]
    \centering
    \includegraphics[width=\linewidth]{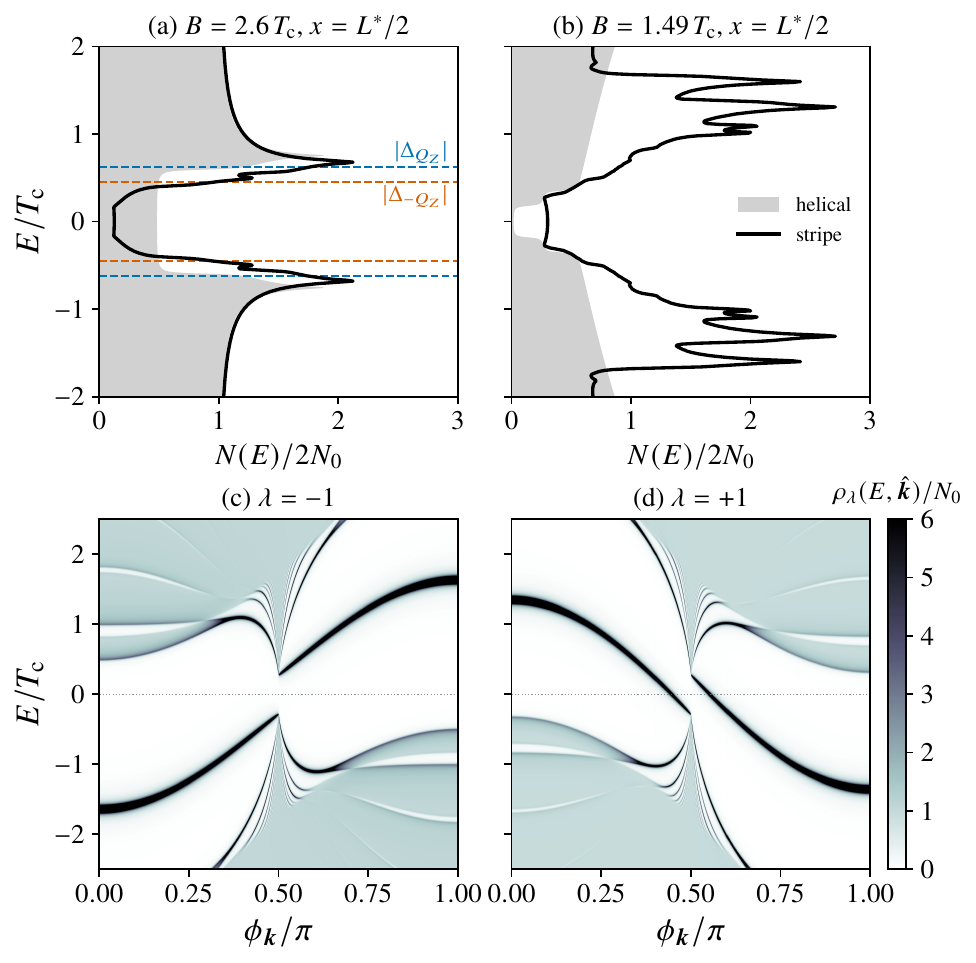}
    \caption{%
    LDOS at the minimum of $|\Delta(x)|$, $x=L^*/2$, at $T=0.1\,\Tc$.
    (a) $B=2.6\,\Tc$ and (b) $B=1.49\,\Tc$: $N(E)/2N_0$ (solid line) compared with that of the helical state at the same $B$ (shaded).
    The dashed lines in (a) indicate $E=\pm|\Delta_{Q_Z}|$ (blue) and $\pm|\Delta_{-Q_Z}|$ (orange), where $|\Delta_{\pm Q_Z}|$ are the amplitudes of the Fourier components at $q_m\approx\pm Q_Z$ in Fig.~\ref{fig:phase_diagram}(d).
    (c,d) Angle-resolved LDOS $\rho_\lambda(E,\hat{\bm{k}})/N_0$ for (c) $\lambda=-1$ and (d) $\lambda=+1$ at $B=1.49\,\Tc$.
    }
    \label{fig:LDOS}
\end{figure}
On the high-field side [Fig.~\ref{fig:LDOS}(a)], the pair-broken inner band ($\lambda = +$) in the strong helical state gives rise to a finite density of states at zero energy (shaded area)~\cite{agterberg_magnetic-field-induced_2007}.
In the stripe state, the $-Q$ component [Fig.~\ref{fig:phase_diagram}(d)] allows the inner band to pair with its favored momentum.
The LDOS thus shows a two-gap structure with small residual in-gap spectral weight (solid line).\par
On the low-field side [Fig.~\ref{fig:LDOS}(b)], while the weak helical state is fully gapped, the stripe state exhibits a finite density of states at zero energy owing to bound states around the gray soliton core.
To understand the bound states, we analyze the Andreev equation for a model soliton profile that closely approximates the self-consistent gray-soliton profile~\cite{SM}. 
The equation can be reduced to Schr\"{o}dinger-type equations with modified P\"{o}schl--Teller potential wells. 
The dispersion of the lowest bound-state branch observed in the angle-resolved LDOS [Figs.~\ref{fig:LDOS}(c) and \ref{fig:LDOS}(d)] is approximately given by
\begin{equation}
    E_{0,\lambda}(\phik) \approx -\sgn{\cos{\phik}}\Delta_1 + (\lambda B + \varv_{\mathrm{F}}Q/2)\cos{\phik},
\end{equation}
where $\Delta_1=|\Delta(L^*/2)|$.
This expression extends the results for a gray soliton moving in a one-dimensional condensate~\cite{carr_stationary_2000a,carr_stationary_2000b,efimkin_moving_2015,spuntarelli_gray_2011} to the present 2D system, with the role of the soliton velocity played by the intrinsic momentum $Q$ in the helical state.
Since $Q$ enters together with the Zeeman shift $\lambda B$, which has opposite signs in the two bands, the dispersion is asymmetric between the bands, and only the branch for $\lambda=+1$ crosses zero energy [Fig.~\ref{fig:LDOS}(d)].
The emergence of additional bound states near $\phik=\pi/2$ can also be understood from the Schr\"{o}dinger-type equations.
As $\phik$ approaches $\pi/2$, the coefficient of the kinetic term, proportional to $(\varv_{\mathrm{F}}\cos\phik)^2$, decreases, and the number of bound states accommodated by the potential wells grows as $1/|\cos\phik|$. 
In this limit, each Andreev level approaches either local gap edge, $\pm \Delta_1$. 
The extrema of the bound-state branches give rise to one-dimensional van Hove singularities, producing the peaks around $|E|\approx\Tc$ in Fig.~\ref{fig:LDOS}(b).\par
With increasing $B$, the period shrinks and the bound states on neighboring solitons overlap to form bands.
Because the decay length of the bound states scales with $\varv_{\mathrm{F}}|\cos\phik|$,
the overlap develops first near $\phik=0$ and $\pi$~\cite{SM}, while the bound states near $\phik=\pi/2$ remain localized.
The low-field spectrum thus evolves continuously into the gap-like spectrum on the high-field side [Fig.~\ref{fig:LDOS}(a)], with the residual in-gap spectral weight originating from the bound states near $\phik=\pi/2$.
These low-energy spectral features, absent in the corresponding helical states, provide signatures of the stripe state accessible by scanning tunneling spectroscopy.\par
\textit{Conclusion}---
We have determined the phase diagram of finite-momentum superconductivity in the 2D Rashba--Zeeman model, highlighting the existence of the gray soliton lattice.
We have revealed that the attractive interaction between gray solitons stabilizes a soliton lattice, leading to a first-order transition that preempts the transition between the two helical states.
\par
Competition between pair momenta favored by different electronic subsystems is not specific to the Rashba--Zeeman model.
Similar competition occurs in multilayers with staggered RSOC, where a first-order transition to a complex-stripe phase has been theoretically proposed~\cite{yoshida_complex-stripe_2013}, and in layered Ising superconductors, where a first-order transition to a possible orbital FFLO state has been reported~\cite{wan_orbital_2023, xie_orbital_2023, cao_spectroscopic_2026}.
Attractive interaction between solitons, as found in this work, may underlie such first-order transitions.\par
Our results suggest that the stripe state and its solitons should be taken into account in understanding the SDE.
Thus, investigating the response of the soliton lattice to an applied current, including possible current-driven transitions between the helical and stripe states, is an important next step.

\begin{acknowledgments}
\textit{Acknowledgments}---This work was supported by JSPS KAKENHI Grant Numbers JP24K17000 and JP23K22492.
K.M. acknowledges support from the Division for Interdisciplinary Advanced Research and Education (DIARE), Tohoku University.
\end{acknowledgments}

\bibliography{refs,notes,refs_ym}

@misc{SM,
  note = {See Supplemental Material at [URL] for the derivation of the Eilenberger equations in the helical basis, the choice of the band phase, and the free-energy functional.}
}

@article{agterberg_magnetic-field-induced_2007,
  title = {Magnetic-Field-Induced Helical and Stripe Phases in {{Rashba}} Superconductors},
  author = {Agterberg, D. F. and Kaur, R. P.},
  year = 2007,
  month = feb,
  volume = {75},
  number = {6},
  pages = {064511},
  publisher = {American Physical Society},
  doi = {10.1103/PhysRevB.75.064511},
  journal = {Phys. Rev. B}
}

@article{agterberg_microscopic_2014,
  title = {Microscopic Prediction of Skyrmion Lattice State in Clean Interface Superconductors},
  author = {Agterberg, Daniel F. and Babaev, Egor and Garaud, Julien},
  year = 2014,
  month = aug,
  volume = {90},
  number = {6},
  pages = {064509},
  publisher = {American Physical Society},
  doi = {10.1103/PhysRevB.90.064509},
  journal = {Phys. Rev. B}
}

@article{ando_observation_2020,
  title = {Observation of Superconducting Diode Effect},
  author = {Ando, Fuyuki and Miyasaka, Yuta and Li, Tian and Ishizuka, Jun and Arakawa, Tomonori and Shiota, Yoichi and Moriyama, Takahiro and Yanase, Youichi and Ono, Teruo},
  year = 2020,
  month = aug,
  journal = {Nature},
  volume = {584},
  number = {7821},
  pages = {373--376},
  publisher = {Nature Publishing Group},
  issn = {1476-4687},
  doi = {10.1038/s41586-020-2590-4}
}

@article{aoyama_stripe_2024,
  title = {Stripe Order and Diode Effect in Two-Dimensional {{Rashba}} Superconductors},
  author = {Aoyama, Kazushi},
  year = 2024,
  month = jan,
  volume = {109},
  number = {2},
  pages = {024516},
  publisher = {American Physical Society},
  doi = {10.1103/PhysRevB.109.024516},
  journal = {Phys. Rev. B}
}

@article{barzykin_inhomogeneous_2002,
  title = {Inhomogeneous {{Stripe Phase Revisited}} for {{Surface Superconductivity}}},
  author = {Barzykin, Victor},
  year = 2002,
  volume = {89},
  number = {22},
  pages = {227002},
  doi = {10.1103/PhysRevLett.89.227002},
  journal = {Phys. Rev. Lett.}
}

@article{burkhardt_fulde-ferrell-larkin-ovchinnikov_1994,
  title = {Fulde-{{Ferrell-Larkin-Ovchinnikov}} State in Layered Superconductors},
  author = {Burkhardt, H. and Rainer, D.},
  year = 1994,
  journal = {Annalen der Physik},
  volume = {506},
  number = {3},
  pages = {181--194},
  issn = {1521-3889},
  doi = {10.1002/andp.19945060305}
}

@article{buzdin_generalized_1997,
  title = {Generalized {{Ginzburg-Landau}} Theory for Nonuniform {{FFLO}} Superconductors},
  author = {Buzdin, A. I. and Kachkachi, H.},
  year = 1997,
  month = feb,
  journal = {Physics Letters A},
  volume = {225},
  number = {4},
  pages = {341--348},
  issn = {0375-9601},
  doi = {10.1016/S0375-9601(96)00894-8}
}

@article{cao_spectroscopic_2026,
  title = {Spectroscopic Evidence for a First-Order Transition to a Possible Orbital {{Fulde-Ferrell-Larkin-Ovchinnikov}} State},
  author = {Cao, Zongzheng and Liao, Menghan and Yan, Hongyi and Zhu, Yuying and Zhang, Liguo and Watanabe, Kenji and Taniguchi, Takashi and Morpurgo, Alberto F. and Liu, Haiwen and Xue, Qi-Kun and Zhang, Ding},
  year = 2026,
  month = may,
  volume = {17},
  number = {1},
  pages = {6331},
  publisher = {Nature Publishing Group},
  issn = {2041-1723},
  doi = {10.1038/s41467-026-72134-z},
  journal = {Nat. Commun.}
}

@article{carr_stationary_2000a,
  title = {Stationary Solutions of the One-Dimensional Nonlinear {{Schr\"odinger}} Equation. {{I}}. {{Case}} of Repulsive Nonlinearity},
  author = {Carr, L. D. and Clark, Charles W. and Reinhardt, W. P.},
  year = 2000,
  month = nov,
  volume = {62},
  number = {6},
  pages = {063610},
  issn = {1050-2947, 1094-1622},
  doi = {10.1103/PhysRevA.62.063610},
  journal = {Phys. Rev. A}
}

@article{carr_stationary_2000b,
  title = {Stationary Solutions of the One-Dimensional Nonlinear {{Schr\"odinger}} Equation. {{II}}. {{Case}} of Attractive Nonlinearity},
  author = {Carr, L. D. and Clark, Charles W. and Reinhardt, W. P.},
  year = 2000,
  month = nov,
  volume = {62},
  number = {6},
  pages = {063611},
  issn = {1050-2947, 1094-1622},
  doi = {10.1103/PhysRevA.62.063611},
  journal = {Phys. Rev. A}
}

@article{daido_intrinsic_2022,
  title = {Intrinsic {{Superconducting Diode Effect}}},
  author = {Daido, Akito and Ikeda, Yuhei and Yanase, Youichi},
  year = 2022,
  month = jan,
  volume = {128},
  number = {3},
  pages = {037001},
  publisher = {American Physical Society},
  doi = {10.1103/PhysRevLett.128.037001},
  journal = {Phys. Rev. Lett.}
}

@article{daido_nonreciprocal_2025,
  title = {Nonreciprocal {{Current-Induced Zero-Resistance State}} in {{Valley-Polarized Superconductors}}},
  author = {Daido, Akito and Yanase, Youichi and Law, K. T.},
  year = 2025,
  month = dec,
  volume = {135},
  number = {23},
  pages = {236001},
  publisher = {American Physical Society},
  doi = {10.1103/1ljl-bghn},
  journal = {Phys. Rev. Lett.}
}

@article{daido_superconducting_2022,
  title = {Superconducting Diode Effect and Nonreciprocal Transition Lines},
  author = {Daido, Akito and Yanase, Youichi},
  year = 2022,
  month = nov,
  volume = {106},
  number = {20},
  pages = {205206},
  publisher = {American Physical Society},
  doi = {10.1103/PhysRevB.106.205206},
  journal = {Phys. Rev. B}
}

@article{dan_quasiclassical_2015,
  title = {Quasiclassical Analysis of Vortex Lattice States in {{Rashba}} Noncentrosymmetric Superconductors},
  author = {Dan, Yuichiro and Ikeda, Ryusuke},
  year = 2015,
  month = oct,
  volume = {92},
  number = {14},
  pages = {144504},
  issn = {1098-0121, 1550-235X},
  doi = {10.1103/PhysRevB.92.144504},
  journal = {Phys. Rev. B}
}

@incollection{de_gennes_phase_1975,
  title = {Phase {{Transition}} and {{Turbulence}}: {{An Introduction}}},
  shorttitle = {Phase {{Transition}} and {{Turbulence}}},
  booktitle = {Fluctuations, {{Instabilities}}, and {{Phase Transitions}}},
  author = {{de Gennes}, P. G.},
  editor = {Riste, Tormod},
  year = 1975,
  pages = {1--18},
  publisher = {Springer US},
  address = {Boston, MA},
  doi = {10.1007/978-1-4615-8912-9_1},
  isbn = {978-1-4615-8912-9}
}

@article{dimitrova_theory_2007,
  title = {Theory of a Two-Dimensional Superconductor with Broken Inversion Symmetry},
  author = {Dimitrova, Ol'ga and Feigel'man, M. V.},
  year = 2007,
  month = jul,
  volume = {76},
  number = {1},
  pages = {014522},
  publisher = {American Physical Society},
  doi = {10.1103/PhysRevB.76.014522},
  journal = {Phys. Rev. B}
}

@article{efimkin_moving_2015,
  title = {Moving Solitons in a One-Dimensional Fermionic Superfluid},
  author = {Efimkin, Dmitry K. and Galitski, Victor},
  year = 2015,
  month = feb,
  volume = {91},
  number = {2},
  pages = {023616},
  issn = {1050-2947, 1094-1622},
  doi = {10.1103/PhysRevA.91.023616},
  journal = {Phys. Rev. A}
}

@article{fulde_superconductivity_1964,
  title = {Superconductivity in a {{Strong Spin-Exchange Field}}},
  author = {Fulde, Peter and Ferrell, Richard A.},
  year = 1964,
  month = aug,
  volume = {135},
  number = {3A},
  pages = {A550-A563},
  publisher = {American Physical Society},
  doi = {10.1103/PhysRev.135.A550},
  journal = {Phys. Rev.}
}

@article{he_phenomenological_2022,
  title = {A Phenomenological Theory of Superconductor Diodes},
  author = {He, James Jun and Tanaka, Yukio and Nagaosa, Naoto},
  year = 2022,
  month = may,
  volume = {24},
  number = {5},
  pages = {053014},
  publisher = {IOP Publishing},
  issn = {1367-2630},
  doi = {10.1088/1367-2630/ac6766},
  journal = {New J. Phys.}
}

@article{houzet_quasiclassical_2015,
  title = {Quasiclassical Theory of Disordered {{Rashba}} Superconductors},
  author = {Houzet, Manuel and Meyer, Julia S.},
  year = 2015,
  month = jul,
  volume = {92},
  number = {1},
  pages = {014509},
  publisher = {American Physical Society},
  doi = {10.1103/PhysRevB.92.014509},
  journal = {Phys. Rev. B}
}

@article{ilic_theory_2022,
  title = {Theory of the {{Supercurrent Diode Effect}} in {{Rashba Superconductors}} with {{Arbitrary Disorder}}},
  author = {Ili{\'c}, S. and Bergeret, F. S.},
  year = 2022,
  month = apr,
  volume = {128},
  number = {17},
  pages = {177001},
  publisher = {American Physical Society},
  doi = {10.1103/PhysRevLett.128.177001},
  journal = {Phys. Rev. Lett.}
}

@article{imajo_emergent_2022,
  title = {Emergent Anisotropy in the {{Fulde}}--{{Ferrell}}--{{Larkin}}--{{Ovchinnikov}} State},
  author = {Imajo, Shusaku and Nomura, Toshihiro and Kohama, Yoshimitsu and Kindo, Koichi},
  year = 2022,
  month = oct,
  volume = {13},
  number = {1},
  pages = {5590},
  publisher = {Nature Publishing Group},
  issn = {2041-1723},
  doi = {10.1038/s41467-022-33354-1},
  journal = {Nat. Commun.}
}

@article{kaur_helical_2005,
  title = {Helical {{Vortex Phase}} in the {{Noncentrosymmetric CePt}}{\textsubscript{3}}{{Si}}},
  author = {Kaur, R. P. and Agterberg, D. F. and Sigrist, M.},
  year = 2005,
  month = apr,
  volume = {94},
  number = {13},
  pages = {137002},
  issn = {0031-9007, 1079-7114},
  doi = {10.1103/PhysRevLett.94.137002},
  journal = {Phys. Rev. Lett.}
}

@article{kawarazaki_magnetic-field-induced_2022,
  title = {Magnetic-Field-Induced Polarity Oscillation of Superconducting Diode Effect},
  author = {Kawarazaki, Ryo and Narita, Hideki and Miyasaka, Yuta and Ikeda, Yuhei and Hisatomi, Ryusuke and Daido, Akito and Shiota, Yoichi and Moriyama, Takahiro and Yanase, Youichi and Ognev, Alexey V. and Samardak, Alexander S. and Ono, Teruo},
  year = 2022,
  month = jan,
  volume = {15},
  number = {11},
  pages = {113001},
  publisher = {IOP Publishing},
  issn = {1882-0786},
  doi = {10.35848/1882-0786/ac99b9},
  journal = {Appl. Phys. Express}
}

@article{kinjo_superconducting_2022,
  title = {Superconducting Spin Smecticity Evidencing the {{Fulde-Ferrell-Larkin-Ovchinnikov}} State in {{Sr}}{\textsubscript{2}}{{RuO}}{\textsubscript{4}}},
  author = {Kinjo, K. and Manago, M. and Kitagawa, S. and Mao, Z. Q. and Yonezawa, S. and Maeno, Y. and Ishida, K.},
  year = 2022,
  month = apr,
  journal = {Science},
  volume = {376},
  number = {6591},
  pages = {397--400},
  publisher = {American Association for the Advancement of Science},
  doi = {10.1126/science.abb0332}
}

@article{larkin_nonuniform_1965,
  title = {{Nonuniform state of superconductors}},
  author = {Larkin, A. I. and Ovchinnikov, Yu N.},
  year = 1965,
  volume = {20},
  pages = {762},
  note = {[Zh. Eksp. Teor. Fiz. {\bf 47}, 1136 (1964)]},
  journal = {Sov. Phys. JETP}
}

@article{machida_superconductivity_1984,
  title = {Superconductivity under a Ferromagnetic Molecular Field},
  author = {Machida, Kazushige and Nakanishi, Hiizu},
  year = 1984,
  month = jul,
  volume = {30},
  number = {1},
  pages = {122--133},
  publisher = {American Physical Society},
  doi = {10.1103/PhysRevB.30.122},
  journal = {Phys. Rev. B}
}

@article{masaki_chiral_2018,
  title = {Chiral Solitons in Monoaxial Chiral Magnets in Tilted Magnetic Field},
  author = {Masaki, Yusuke and Aoki, Ryuya and Togawa, Yoshihiko and Kato, Yusuke},
  year = 2018,
  month = sep,
  volume = {98},
  number = {10},
  pages = {100402},
  issn = {2469-9950, 2469-9969},
  doi = {10.1103/PhysRevB.98.100402},
  journal = {Phys. Rev. B}
}

@article{masaki_instabilities_2020,
  title = {Instabilities in Monoaxial Chiral Magnets under a Tilted Magnetic Field},
  author = {Masaki, Yusuke},
  year = 2020,
  month = jun,
  volume = {101},
  number = {21},
  pages = {214424},
  issn = {2469-9950, 2469-9969},
  doi = {10.1103/PhysRevB.101.214424},
  journal = {Phys. Rev. B}
}

@article{matsuda_fuldeferrelllarkinovchinnikov_2007,
  title = {Fulde--{{Ferrell}}--{{Larkin}}--{{Ovchinnikov State}} in {{Heavy Fermion Superconductors}}},
  author = {Matsuda, Yuji and Shimahara, Hiroshi},
  year = 2007,
  month = may,
  volume = {76},
  number = {5},
  pages = {051005},
  publisher = {The Physical Society of Japan},
  issn = {0031-9015},
  doi = {10.1143/JPSJ.76.051005},
  journal = {J. Phys. Soc. Jpn.}
}

@article{matsuo_phase_1998,
  title = {Phase {{Diagram}} of the {{Fulde-Ferrell-Larkin-Ovchinnikov State}} in a {{Three-Dimensional Superconductor}}},
  author = {Matsuo, Shigemasa and Higashitani, Seiji and Nagato, Yasushi and Nagai, Katsuhiko},
  year = 1998,
  month = jan,
  volume = {67},
  number = {1},
  pages = {280--289},
  publisher = {The Physical Society of Japan},
  issn = {0031-9015},
  doi = {10.1143/JPSJ.67.280},
  journal = {J. Phys. Soc. Jpn.}
}

@article{mayaffre_evidence_2014,
  title = {Evidence of {{Andreev}} Bound States as a Hallmark of the {{FFLO}} Phase in {$\kappa$}-({{BEDT-TTF}}){\textsubscript{2}}{{Cu}}({{NCS}}){\textsubscript{2}}},
  author = {Mayaffre, H. and Kr{\"a}mer, S. and Horvati{\'c}, M. and Berthier, C. and Miyagawa, K. and Kanoda, K. and Mitrovi{\'c}, V. F.},
  year = 2014,
  month = dec,
  volume = {10},
  number = {12},
  pages = {928--932},
  publisher = {Nature Publishing Group},
  issn = {1745-2481},
  doi = {10.1038/nphys3121},
  journal = {Nat. Phys.}
}

@article{mizushima_fuldeferrelllarkinovchinnikov_2014,
  title = {Fulde--{{Ferrell}}--{{Larkin}}--{{Ovchinnikov States}} in {{Two-Band Superconductors}}},
  author = {Mizushima, Takeshi and Takahashi, Masahiro and Machida, Kazushige},
  year = 2014,
  month = feb,
  volume = {83},
  number = {2},
  pages = {023703},
  publisher = {The Physical Society of Japan},
  issn = {0031-9015},
  doi = {10.7566/JPSJ.83.023703},
  journal = {J. Phys. Soc. Jpn.}
}

@article{mizushima_topological_2005,
  title = {Topological {{Structure}} of a {{Vortex}} in the {{Fulde-Ferrell-Larkin-Ovchinnikov State}}},
  author = {Mizushima, T. and Machida, K. and Ichioka, M.},
  year = 2005,
  month = sep,
  volume = {95},
  number = {11},
  pages = {117003},
  publisher = {American Physical Society},
  doi = {10.1103/PhysRevLett.95.117003},
  journal = {Phys. Rev. Lett.}
}

@article{nagaosa_nonreciprocal_2024,
  title = {Nonreciprocal {{Transport}} and {{Optical Phenomena}} in {{Quantum Materials}}},
  author = {Nagaosa, Naoto and Yanase, Youichi},
  year = 2024,
  month = mar,
  volume = {15},
  pages = {63--83},
  publisher = {Annual Reviews},
  issn = {1947-5454, 1947-5462},
  doi = {10.1146/annurev-conmatphys-032822-033734},
  journal = {Annu. Rev. Condens. Matter Phys.}
}

@article{radovan_magnetic_2003,
  title = {Magnetic Enhancement of Superconductivity from Electron Spin Domains},
  author = {Radovan, H. A. and Fortune, N. A. and Murphy, T. P. and Hannahs, S. T. and Palm, E. C. and Tozer, S. W. and Hall, D.},
  year = 2003,
  month = sep,
  journal = {Nature},
  volume = {425},
  number = {6953},
  pages = {51--55},
  publisher = {Nature Publishing Group},
  issn = {1476-4687},
  doi = {10.1038/nature01842}
}

@misc{schopohl_transformation_1998,
  title = {Transformation of the {{Eilenberger Equations}} of {{Superconductivity}} to a {{Scalar Riccati Equation}}},
  author = {Schopohl, N.},
  year = 1998,
  month = apr,
  number = {arXiv:cond-mat/9804064},
  eprint = {cond-mat/9804064},
  publisher = {arXiv},
  archiveprefix = {arXiv}
}

@article{smidman_superconductivity_2017,
  title = {Superconductivity and Spin--Orbit Coupling in Non-Centrosymmetric Materials: A Review},
  shorttitle = {Superconductivity and Spin--Orbit Coupling in Non-Centrosymmetric Materials},
  author = {Smidman, M and Salamon, M B and Yuan, H Q and Agterberg, D F},
  year = 2017,
  month = jan,
  volume = {80},
  number = {3},
  pages = {036501},
  publisher = {IOP Publishing},
  issn = {0034-4885},
  doi = {10.1088/1361-6633/80/3/036501},
  journal = {Rep. Prog. Phys.}
}

@article{spuntarelli_gray_2011,
  title = {Gray Solitons in a Strongly Interacting Superfluid {{Fermi}} Gas},
  author = {Spuntarelli, Andrea and Carr, Lincoln D and Pieri, Pierbiagio and Strinati, Giancarlo C},
  year = 2011,
  month = mar,
  volume = {13},
  number = {3},
  pages = {035010},
  issn = {1367-2630},
  doi = {10.1088/1367-2630/13/3/035010},
  journal = {New J. Phys.}
}

@article{sugiura_josephson_2019,
  title = {Josephson Vortex Dynamics and {{Fulde-Ferrell-Larkin-Ovchinnikov}} Superconductivity in the Layered Organic Superconductor {$\beta{''}$}-({{BEDT-TTF}}){\textsubscript{2}}{{SF}}{\textsubscript{5}}{{CH}}{\textsubscript{2}}{{CF}}{\textsubscript{2}}{{SO}}{\textsubscript{3}}},
  author = {Sugiura, Shiori and Terashima, Taichi and Uji, Shinya and Yasuzuka, Syuma and Schlueter, John A.},
  year = 2019,
  month = jul,
  volume = {100},
  number = {1},
  pages = {014515},
  publisher = {American Physical Society},
  doi = {10.1103/PhysRevB.100.014515},
  journal = {Phys. Rev. B}
}

@article{suzuki_field_2011,
  title = {Field {{Evolution}} of the {{Fulde}}--{{Ferrell}}--{{Larkin}}--{{Ovchinnikov State}} in a {{Superconductor}} with {{Strong Pauli Effects}}},
  author = {Suzuki, Kenta M. and Tsutsumi, Yasumasa and Nakai, Noriyuki and Ichioka, Masanori and Machida, Kazushige},
  year = 2011,
  month = dec,
  volume = {80},
  number = {12},
  pages = {123706},
  publisher = {The Physical Society of Japan},
  issn = {0031-9015},
  doi = {10.1143/JPSJ.80.123706},
  journal = {J. Phys. Soc. Jpn.}
}

@article{vorontsov_phase_2005,
  title = {Phase Diagram and Spectroscopy of {{Fulde-Ferrell-Larkin-Ovchinnikov}} States of Two-Dimensional {\emph{d}}-Wave Superconductors},
  author = {Vorontsov, A. B. and Sauls, J. A. and Graf, M. J.},
  year = 2005,
  month = nov,
  volume = {72},
  number = {18},
  pages = {184501},
  publisher = {American Physical Society},
  doi = {10.1103/PhysRevB.72.184501},
  journal = {Phys. Rev. B}
}

@article{wan_orbital_2023,
  title = {Orbital {{Fulde}}--{{Ferrell}}--{{Larkin}}--{{Ovchinnikov}} State in an {{Ising}} Superconductor},
  author = {Wan, Puhua and Zheliuk, Oleksandr and Yuan, Noah F. Q. and Peng, Xiaoli and Zhang, Le and Liang, Minpeng and Zeitler, Uli and Wiedmann, Steffen and Hussey, Nigel E. and Palstra, Thomas T. M. and Ye, Jianting},
  year = 2023,
  month = jul,
  journal = {Nature},
  volume = {619},
  number = {7968},
  pages = {46--51},
  publisher = {Nature Publishing Group},
  issn = {1476-4687},
  doi = {10.1038/s41586-023-05967-z}
}

@article{wang_local_2006,
  title = {Local {{Tunneling Spectroscopy}} as a {{Signature}} of the {{Fulde-Ferrell-Larkin-Ovchinnikov State}} in {\emph{s}}- and {\emph{d}}-{{Wave Superconductors}}},
  author = {Wang, Qian and Chen, H.-Y. and Hu, C.-R. and Ting, C. S.},
  year = 2006,
  month = mar,
  volume = {96},
  number = {11},
  pages = {117006},
  publisher = {American Physical Society},
  doi = {10.1103/PhysRevLett.96.117006},
  journal = {Phys. Rev. Lett.}
}

@article{xie_inhomogeneous_2024,
  title = {Inhomogeneous Stripe Phase and Tunable {{Majorana}} Zero Modes in {{Rashba}} S-Wave Superconducting Systems in the Presence of in-Plane {{Zeeman}} Field},
  author = {Xie, Yue and Chai, Rui-Feng and Zhu, Xiaoyu and Zha, Guo-Qiao},
  year = 2024,
  month = sep,
  volume = {136},
  number = {12},
  pages = {124303},
  issn = {0021-8979},
  doi = {10.1063/5.0232158},
  journal = {J. Appl. Phys.}
}

@article{xie_orbital_2023,
  title = {Orbital {{Fulde-Ferrell Pairing State}} in {{Moir\'e Ising Superconductors}}},
  author = {Xie, Ying-Ming and Law, K. T.},
  year = 2023,
  month = jul,
  volume = {131},
  number = {1},
  pages = {016001},
  publisher = {American Physical Society},
  doi = {10.1103/PhysRevLett.131.016001},
  journal = {Phys. Rev. Lett.}
}

@article{yoshida_complex-stripe_2013,
  title = {Complex-{{Stripe Phases Induced}} by {{Staggered Rashba Spin}}--{{Orbit Coupling}}},
  author = {Yoshida, Tomohiro and Sigrist, Manfred and Yanase, Youichi},
  year = 2013,
  month = jul,
  volume = {82},
  number = {7},
  pages = {074714},
  publisher = {The Physical Society of Japan},
  issn = {0031-9015},
  doi = {10.7566/JPSJ.82.074714},
  journal = {J. Phys. Soc. Jpn.}
}

@article{yuan_supercurrent_2022,
  title = {Supercurrent Diode Effect and Finite-Momentum Superconductors},
  author = {Yuan, Noah F. Q. and Fu, Liang},
  year = 2022,
  month = apr,
  volume = {119},
  number = {15},
  pages = {e2119548119},
  publisher = {Proceedings of the National Academy of Sciences},
  doi = {10.1073/pnas.2119548119},
  journal = {Proc. Natl. Acad. Sci.}
}

@article{yuan_topological_2021,
  title = {Topological Metals and Finite-Momentum Superconductors},
  author = {Yuan, Noah F. Q. and Fu, Liang},
  year = 2021,
  volume = {118},
  number = {3},
  pages = {e2019063118},
  doi = {10.1073/pnas.2019063118},
  journal = {Proc. Natl. Acad. Sci.}
}

@article{zwicknagl_critical_2017,
  title = {Critical {{Magnetic Field}} of {{Ultra-Thin Superconducting Films}} and {{Interfaces}}},
  author = {Zwicknagl, Gertrud and Jahns, Simon and Fulde, Peter},
  year = 2017,
  month = aug,
  volume = {86},
  number = {8},
  pages = {083701},
  publisher = {The Physical Society of Japan},
  issn = {0031-9015},
  doi = {10.7566/JPSJ.86.083701},
  journal = {J. Phys. Soc. Jpn.}
}

@article{Shinozaki2018,
  title = {Intrinsic Hysteresis Due to the Surface Barrier for Chiral Solitons in Monoaxial Chiral Helimagnets},
  author = {Shinozaki, Misako and Masaki, Yusuke and Aoki, Ryuya and Togawa, Yoshihiko and Kato, Yusuke},
  year = {2018},
  journaltitle = {Physical Review B},
  journal = {Phys. Rev. B},
  volume = {97},
  number = {21},
  pages = {214413},
  doi = {10.1103/PhysRevB.97.214413},
  url = {https://link.aps.org/doi/10.1103/PhysRevB.97.214413}
}

@article{Babaev2005,
  title = {Semi-{{Meissner}} State and Neither Type-{{I}} nor Type-{{II}} Superconductivity in Multicomponent Superconductors},
  author = {Babaev, Egor and Speight, Martin},
  year = {2005},
  journaltitle = {Physical Review B},
  journal = {Phys. Rev. B},
  volume = {72},
  number = {18},
  pages = {180502},
  doi = {10.1103/PhysRevB.72.180502},
  url = {https://link.aps.org/doi/10.1103/PhysRevB.72.180502}
}

@article{Babaev2010,
  title = {Type-1.5 {{Superconducting State}} from an {{Intrinsic Proximity Effect}} in {{Two-Band Superconductors}}},
  author = {Babaev, Egor and Carlström, Johan and Speight, Martin},
  year = {2010},
  journaltitle = {Physical Review Letters},
  journal = {Phys. Rev. Lett.},
  volume = {105},
  number = {6},
  pages = {067003},
  publisher = {American Physical Society},
  doi = {10.1103/PhysRevLett.105.067003},
  url = {https://link.aps.org/doi/10.1103/PhysRevLett.105.067003}
}

@article{Loudon2018,
  title = {Direct Observation of Attractive Skyrmions and Skyrmion Clusters in the Cubic Helimagnet {$\mathrm{Cu}_2\mathrm{OSeO}_3$}},
  author = {Loudon, J. C. and Leonov, A. O. and Bogdanov, A. N. and Hatnean, M. Ciomaga and Balakrishnan, G.},
  year = {2018},
  journaltitle = {Physical Review B},
  journal = {Phys. Rev. B},
  volume = {97},
  number = {13},
  pages = {134403},
  publisher = {American Physical Society},
  doi = {10.1103/PhysRevB.97.134403},
  url = {https://link.aps.org/doi/10.1103/PhysRevB.97.134403}
}

@article{Leonov2018,
  title = {Crossover of Skyrmion and Helical Modulations in Noncentrosymmetric Ferromagnets},
  author = {Leonov, Andrey O and Bogdanov, Alexei N},
  year = {2018},
  journaltitle = {New Journal of Physics},
  journal = {New J. Phys.},
  volume = {20},
  number = {4},
  pages = {043017},
  doi = {10.1088/1367-2630/aab702},
  url = {http://stacks.iop.org/1367-2630/20/i=4/a=043017?key=crossref.71270dfaaf37d780458bf537fc6b2ce5}
}

@article{Bean1964,
  title = {Surface {{Barrier}} in {{Type-II Superconductors}}},
  author = {Bean, C. P. and Livingston, J. D.},
  year = {1964},
  journaltitle = {Physical Review Letters},
  journal = {Phys. Rev. Lett.},
  volume = {12},
  number = {1},
  pages = {14--16},
  doi = {10.1103/PhysRevLett.12.14},
  url = {https://link.aps.org/doi/10.1103/PhysRevLett.12.14}
}

@article{James1997,
  title = {Field Penetration and Surface Barriers in Superconducting
         {$\mathrm{Bi}_2\mathrm{Sr}_2\mathrm{CaCu}_2\mathrm{O}_{8+\delta}$} Whiskers},
  author = {James, M. S. and Stoddart, S. T. and Bending, S. J. and Aukkaravittayapun, S. and King, P. J. and Henini, M.},
  year = {1997},
  journaltitle = {Physical Review B},
  journal = {Phys. Rev. B},
  volume = {56},
  number = {10},
  pages = {R5771-R5773},
  publisher = {American Physical Society},
  doi = {10.1103/PhysRevB.56.R5771},
  url = {https://link.aps.org/doi/10.1103/PhysRevB.56.R5771},
  urlyear = {2026}
}

@article{Konczykowski1991,
  title = {Evidence for Surface Barriers and Their Effect on Irreversibility and Lower-Critical-Field Measurements in {{Y-Ba-Cu-O}} Crystals},
  author = {Konczykowski, M. and Burlachkov, L. I. and Yeshurun, Y. and Holtzberg, F.},
  year = {1991},
  journaltitle = {Physical Review B},
  journal = {Phys. Rev. B},
  volume = {43},
  number = {16},
  pages = {13707--13710},
  publisher = {American Physical Society},
  doi = {10.1103/PhysRevB.43.13707},
  url = {https://link.aps.org/doi/10.1103/PhysRevB.43.13707},
  urlyear = {2026}
}

@article{Timoshuk2024,
  title = {Microscopic Solutions for Vortex Clustering in Two-Band Type-1.5 Superconductors},
  author = {Timoshuk, Igor and Babaev, Egor},
  year = {2024},
  journaltitle = {Physical Review B},
  journal = {Phys. Rev. B},
  volume = {110},
  number = {6},
  pages = {064509},
  publisher = {American Physical Society},
  doi = {10.1103/PhysRevB.110.064509},
  url = {https://link.aps.org/doi/10.1103/PhysRevB.110.064509},
  urlyear = {2026}
}

@article{Babaev2012a,
  title = {Type-1.5 Superconductivity in Multiband Systems: {{Magnetic}} Response, Broken Symmetries and Microscopic Theory – {{A}} Brief Overview},
  shorttitle = {Type-1.5 Superconductivity in Multiband Systems},
  author = {Babaev, E. and Carlström, J. and Garaud, J. and Silaev, M. and Speight, J. M.},
  year = {2012},
  journaltitle = {Physica C: Superconductivity},
  journal = {Physica C: Superconductivity},
  volume = {479},
  pages = {2--14},
  doi = {10.1016/j.physc.2012.01.002},
  url = {https://www.sciencedirect.com/science/article/pii/S0921453412000032},
  urlyear = {2026}
}

@article{Babaev2017,
  title = {Type-1.5 Superconductivity in Multicomponent Systems},
  author = {Babaev, E. and Carlström, J. and Silaev, M. and Speight, J. M.},
  year = {2017},
  journaltitle = {Physica C: Superconductivity and its Applications},
  journal = {Physica C: Superconductivity and its Applications},
  volume = {533},
  pages = {20--35},
  doi = {10.1016/j.physc.2016.08.003},
  url = {https://www.sciencedirect.com/science/article/pii/S0921453416301198},
  urlyear = {2026}
}

@article{Schaub1985,
  title = {Phase Diagrams of Systems Exhibiting Incommensurate Structures},
  author = {Schaub, B. and Mukamel, D.},
  year = {1985},
  journaltitle = {Physical Review B},
  journal = {Phys. Rev. B},
  volume = {32},
  number = {10},
  pages = {6385--6393},
  doi = {10.1103/PhysRevB.32.6385},
  url = {https://link.aps.org/doi/10.1103/PhysRevB.32.6385}
}

\end{document}